\documentclass[aps,pra,twocolumn,superscriptaddress]{revtex4-2}
      
\usepackage{amsmath}

\usepackage{multirow,amssymb,amsbsy,amsmath}
\usepackage{graphicx} 
\usepackage{subfigure}
\usepackage{braket}
\usepackage{pifont}

\usepackage[colorlinks,breaklinks]{hyperref}
\makeatletter
\newcommand\org@hypertarget{}
\let\org@hypertarget\hypertarget
\renewcommand\hypertarget[2]{%
\Hy@raisedlink{\org@hypertarget{#1}{}}#2%
  }

\usepackage{xr}  
\usepackage{braket}
  
\makeatother 
\hypersetup{
colorlinks=true, 
linkcolor=blue, 
filecolor=blue, 
urlcolor=blue, 
citecolor=cyan 
}

\begin{document}
 
\title{Reliable global entanglement distribution based on  probabilistic photon sources
} 

\author{Pei-Xi Liu}
\affiliation{Laboratory of Quantum Information, University of Science and Technology of China, Hefei 230026, China}
\affiliation{Anhui Province Key Laboratory of Quantum Network, University of Science and Technology of China, Hefei 230026, China}
\affiliation{CAS Center For Excellence in Quantum Information and Quantum Physics, University of Science and Technology of China, Hefei 230026, China}
\author{Yu-Ping Lin}
\author{Zong-Quan Zhou}
\email{zq\_zhou@ustc.edu.cn}
\author{Chuan-Feng Li}
\author{Guang-Can Guo}
\affiliation{Laboratory of Quantum Information, University of Science and Technology of China, Hefei 230026, China}
\affiliation{Anhui Province Key Laboratory of Quantum Network, University of Science and Technology of China, Hefei 230026, China}
\affiliation{CAS Center For Excellence in Quantum Information and Quantum Physics, University of Science and Technology of China, Hefei 230026, China}
\affiliation{Hefei National Laboratory, University of Science and Technology of China, Hefei 230088, China}
\date{\today}

\begin{abstract}
Probabilistic photon sources (PPS) are the most mature quantum light sources and offer a practical route toward a quantum-repeater-based quantum internet. However, the intrinsic noise from multi-photon emission has hindered the construction of global-scale quantum repeaters with multiple elementary links. Recently, the multiplexed quantum repeater protocol based on time measurements (MQR-TM) has combined high heralding rates with phase robustness in entanglement generation, making it compatible with both fiber and free-space quantum channels. Nevertheless, scaling MQR-TM to multiple links remains challenging, because intrinsic multi-photon noise compromises the faithful swapping and further distribution of temporal entanglement. Here, we develop an efficient time-to-polarization conversion method and incorporate polarization-encoded entanglement swapping into MQR-TM, which filters intrinsic noise while preserving the efficient and phase-robust temporal entanglement generation. Furthermore, by using free-space backbone channels to minimize the nesting level, we show that this MQR-TM-based architecture attains a sub-hertz entanglement distribution rate over 10,000 km with a fidelity exceeding 90\%, using feasible parameters for quantum memories and PPS.
\end{abstract}
\maketitle

\section{Introduction}
Global-scale quantum networking represents one of the ultimate goals of quantum information science. To overcome inevitable channel losses, quantum repeaters have been proposed to efficiently distribute entanglement over long distances~\cite{PhysRevLett.81.5932,duan_long-distance_2001,RevModPhys.83.33}, relying on an entanglement interface between flying photons and atomic memories, as well as entanglement swapping to connect multiple elementary links. While deterministic entanglement sources are preferred in most quantum repeater protocols~\cite{PhysRevLett.130.213601,PhysRevLett.113.053603,PhysRevLett.126.230506,gu_hybrid_2025,PhysRevA.76.050301,boone_entanglement_2015,z1vn-11m5,PhysRevA.95.012319}, such single-atom-based sources lack flexible tunability and are challenging to interface with atomic quantum memories~\cite{PhysRevLett.123.213601,doi:10.1126/sciadv.adi7346,tang_storage_2015,gu_hybrid_2025}. 
Over the past decades, significant efforts have been devoted to developing practical quantum repeater schemes based on PPS~\cite{liu_heralded_2021,lago-rivera_telecom-heralded_2021,wvv1-6lg8,doi:10.1126/science.1140300,yuan_experimental_2008,yu_entanglement_2020,liu_creation_2024}. These PPS are technologically mature and can be readily generated using well-established techniques such as spontaneous parametric down-conversion (SPDC)~\cite{PhysRevX.7.021028,liu_heralded_2021,lago-rivera_telecom-heralded_2021,wvv1-6lg8} and four-wave mixing processes in nonlinear medium~\cite{PhysRevLett.133.083803,mahmudlu_fully_2023,lu_chip-integrated_2019,Rahmouni2024LSA}, as well as Raman scattering in atomic ensemble~\cite{doi:10.1126/science.1140300,yu_entanglement_2020,liu_creation_2024,yuan_experimental_2008,duan_long-distance_2001} .

A fundamental challenge shared by all PPS-based quantum repeaters is the inherent trade-off between entanglement distribution rate (EDR) and fidelity: increasing the source emission probability enhances the heralding rate but simultaneously introduces higher-order multi-photon emissions that degrade the entanglement fidelity~\cite{guha_rate-loss_2015,PhysRevLett.119.170502,krovi_practical_2016}. These spurious multi-photon components contaminate the heralded elementary links and propagate through successive entanglement-swapping operations~\cite{chen_experimental_2017}. To preserve the final fidelity, the excitation probability must therefore be kept extremely low~\cite{simon_quantum_2007}, which makes segmented long-distance implementations practically infeasible at acceptable EDRs~\cite{guha_rate-loss_2015}.


A straightforward solution for reducing required number of elementary links is using free-space quantum channel~\cite{doi:10.1126/science.aan3211,3cxd-t3g5,goswami_satellite-relayed_2023,gundogan_time-delayed_2024,boone_entanglement_2015}. However, the phase instability in atmospheric channel~\cite{li_free-space_2026} hinders the implementation of entanglement distribution schemes based on single-photon-interference (SPI)~\cite{duan_long-distance_2001,liu_creation_2024,doi:10.1126/sciadv.adp6442}, which have high heralding rate but extremely sensitive to phase noise. 
Recently, we proposed a multiplexed quantum repeater protocol based on time measurements (MQR-TM)~\cite{zhu_metropolitan-scale_2026}, which successfully combines the high heralding rate of single-photon-interference (SPI) schemes with the phase robustness of two-photon-interference (TPI) schemes~\cite{PhysRevLett.98.240502,van_leent_entangling_2022,doi:10.1126/science.1221856,hensen_loophole-free_2015} in entanglement generation, making it a promising candidate for practical PPS-based quantum repeaters.
However, extending MQR-TM to scalable quantum networks remains challenging, as spurious heralding events and multi-photon noise would accumulate through entanglement swapping and degrade the entanglement quality with only a few elementary links.
\begin{figure*}[t]
\centering 
\includegraphics[width=0.9 \linewidth]{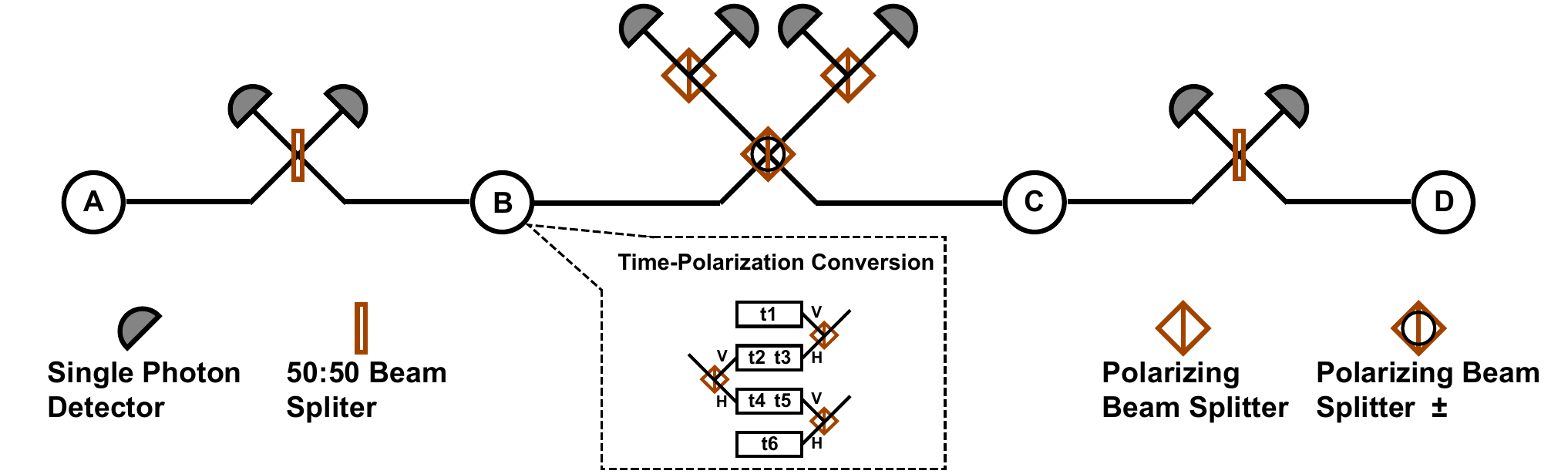}
    \caption{Two-hierarchy schematic of MQR-TM with  polarization-encoded entanglement swapping. Bob and Charlie are located in the same station between Alice and David. Entanglements between Alice \& Bob and Charlie \& David are generated with MQR-TM scheme. The temporal entanglements heralded in elementary links are then converted to polarization qubits for entanglement swapping. The time-polarization conversion (TPC) is implemented using ball-chain method described in the main text. The normal (circular) polarizing beam splitter (PBS) transmits $H(+)$ and reflects $V(-)$ photons, where $H,V$ represent horizontal and vertical polarization states, and $\ket{\pm}=(\ket{H}\pm\ket{V})/\sqrt{2}$. Inset: time-polarization conversion using multimode QMs. Temporal modes heralded at $t_1$\&$t_2$ ($t_3$\&$t_4$, $t_5$\&$t_6$) are read-out at same times and converted to H\&V polarization qubit. At most two heralded dependent modes in each independent mode can be synchronized without additional QMs.
}      
\label{fig:MQRTP}
\end{figure*}

In this work, we investigate how MQR-TM can be extended from phase-robust elementary-link entanglement generation to global-scale quantum networking. 
In Sec.~\ref{sec:mqrtmps}, we review the temporal entanglement generation process of MQR-TM and introduce polarization-encoded entanglement swapping~\cite{PhysRevA.76.012301} to filter the intrinsic noise of the generated temporal entanglement while retaining the high-rate and phase-robust generation process. We analyze the intrinsic success probability and fidelity scaling of different repeater protocols, showing our protocol outperform conventional SPI and TPI schemes. In Sec.~\ref{sec:TPC}, we discuss the time-polarization conversion required for the swapping operation and present the ball-chain method for efficiently synchronizing heralded temporal modes without additional quantum memories. In Sec.~\ref{sec:balloon}, we apply MQR-TM to a semihierarchical architecture based on free-space backbone channels, showing how the reduced nesting depth enables global-scale entanglement distribution with relaxed quantum-memory requirements. Finally, Sec.~\ref{sec:conclusion} summarizes the main results and discusses the prospects of extending MQR-TM-based repeaters toward practical large-scale quantum networks.

\section{MQR-TM with polarization encoded entanglement swapping}
\label{sec:mqrtmps}

The two-hierarchy schematic of the MQR-TM with Polarization-encoded entanglement Swapping (PS) protocol is illustrated in Fig.~\ref{fig:MQRTP}. 
We begin with entanglement generation between nodes A and B using MQR-TM. Here we present a more general analysis of multimode entanglement generation by considering more than one paired detection event for heralding. Consider entanglement generation between nodes A and B with a 50:50 beam splitter (BS) located at the midpoint of the channel followed by two photon detectors.
Each node employs QMs supporting $m$ temporal modes with the duration of one temporal mode $\tau$, and entangled photon pair sources (EPPS) with an emission probability $\rho$ in each temporal mode.
If a pair of entangled photons is emitted at time $t_1=j\tau$ from the EPPS of node A, the state can be expressed as:
\begin{equation}
    \ket{\overbrace{00\cdots0}^{j-1}1\overbrace{0\cdots00}^{m-j}}_{A}\otimes\ket{\overbrace{00\cdots0}^{j-1}1\overbrace{0\cdots00}^{m-j}}_{a},
\end{equation}
where the subscripts $A$ and $a$ represent the stored and flying photons, respectively. When there are two photons in different temporal modes arrive the middle station at time $t_1$ and $t_2$, in the Hilbert space of flying photons the action of the BS gives:
\begin{equation}   
\begin{aligned}
    &\mathbb{H}\ket{t_1}_a\ket{t_2}_b=\\
    &\underbrace{\ket{t_1}_d\ket{t_2}_d-\ket{t_1}_{\widetilde{d}}\ket{t_2}_{\widetilde{d}}}_{\mathrm{two~clicks~at~one~detector}}\,\, + \! \! \underbrace{\ket{t_1}_{\widetilde{d}}\ket{t_2}_d-\ket{t_1}_d\ket{t_2}_{\widetilde{d}}}_{\mathrm{two~clicks~at~different~detectors}},
\end{aligned}
\end{equation}
where $\mathbb{H}$ is the Hadamard gate imposed by the BS, $d$ and ${\widetilde{d}}$ label the two detectors, and vacuum time bins are omitted for clarity. The measurement effectively implement a Bell-state measurement (BSM), projecting two stored photons onto an entangled Bell state $\left|\Psi_{A B}^{ \pm}\right\rangle=\frac{1}{\sqrt{2}}\left(\left|t_1\right\rangle_A\left|t_2\right\rangle_B\pm\left|t_2\right\rangle_A\left|t_1\right\rangle_B\right)$, where the sign $\pm$ is set by the two clicks from the same or different detectors.

\begin{figure*}[t]
\centering 
\includegraphics[width=0.95 \linewidth]{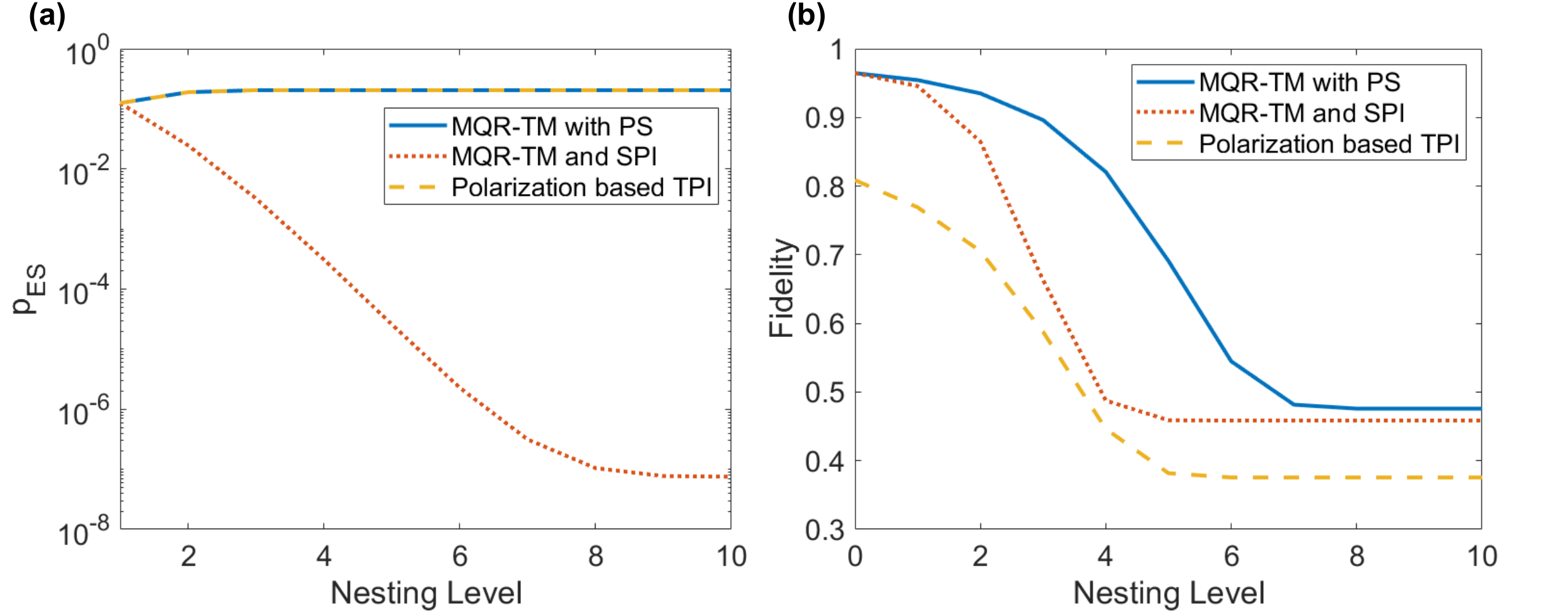}
    \caption{\textbf{(a)} Success probability of entanglement swapping $p_{ES}$ as a function of nesting level in the ideal situation $\eta_l=\eta_D=\eta_M=1, \rho\rightarrow0.$ The blue solid line represents MQR-TM with PS, the red dotted line represents the MQR-TM or SPI~\cite{lago-rivera_telecom-heralded_2021} schemes (including the DLCZ protocol~\cite{duan_long-distance_2001,yu_entanglement_2020,liu_creation_2024,doi:10.1126/science.1140300}), and the yellow dashed line represents polarization-based TPI schemes~\cite{PhysRevLett.98.240502,yuan_experimental_2008,PhysRevLett.119.170502,liu_heralded_2021}. The lines of MQR-TM with PS and polarization-based TPI schemes completely overlap. \textbf{(b)} Fidelity of MQR-TM with PS, MQR-TM or SPI, and polarization-based TPI schemes as a function of nesting level under similar EDR. The elementary link distance is $L_0=10$ km, the memory efficiency is $\eta_M=0.8$, and the detector efficiency is $\eta_D=0.9$. To make a fair comparison, we set $\rho=0.01$ for MQR-TM with PS and MQR-TM or SPI schemes, and $\rho=0.1$ for polarization-based TPI schemes, so that the three schemes achieve roughly equal EDR.
}      
\label{fig:MQRTPperformance}
\end{figure*}

For a modest link efficiency of $\eta_l$ between end nodes and the middle station, there are likely more than one pair of clicks at detectors when $m\eta_l\rho >1$~\cite{zhu_metropolitan-scale_2026}. For instance, if four clicks appear at times $t_1$, $t_2$, $t_3$ and $t_4$, the total Hilbert space can be decomposed into a product space $\mathcal{H}_{t_1t_2t_3t_4}=\mathcal{H}_{t_1t_2}\otimes\mathcal{H}_{t_3t_4}$, allowing entanglement established independently within each time-bin pair.

Entanglement generation based on MQR-TM has 50\% probability of incorrectly heralding time-bin pair, in which both photons originate from the same end of the quantum link. Previous work~\cite{zhu_metropolitan-scale_2026} excluded such cases via post-selection in an elementary link. However, this measurement consumes the entanglements, rendering them unavailable for further use. Considering time-bin entanglements have been heralded between nodes A \& B and C \& D, without post-selection. Nodes B and C are in the same site and perform entanglement swapping using BSM same as entanglement generation stage (one BS and two detectors). Since every heralded time-bin entanglement has 50\% chance of being wrong, only 25\% of the entanglement swapping attempts are possible to be correct. With the 50\% success probability of BSM using linear optics and device losses, the total success probability of entanglement swapping is $\frac{1}{8}\eta_M^2\eta_D^2$, where $\eta_M$ is QM efficiency and $\eta_D$ the efficiency of detectors. The noise terms will exist in all levels of BSM, resulting in a severe decrease in total EDR.


For polarization encoded entanglement distribution, a two-hierarchy entanglement swapping has been developed to filter most of noise terms~\cite{PhysRevLett.119.170502} using two different BSM structures. Here we propose a polarization-encoded BSM in the entanglement swapping process to eliminate the noise terms in MQR-TM.
As illustrated in Fig.~\ref{fig:MQRTP}, after entanglement generation heralded between A \& B and C \& D using MQR-TM, the stored time-bin states in B and C will be synchronized and converted to polarization states ($t_1\Rightarrow H$ and $t_2\Rightarrow V$, see the inset in Fig.~\ref{fig:MQRTP}) by the multichannel QMs with the method discussed later. A coincidence count between two output paths of the PBS$_\pm$ heralds a successful entanglement swapping, which projects the quantum state between A and D to $\left|\Psi_{A D}^{ +}\right\rangle=\frac{1}{\sqrt{2}}\left(\left|t_1\right\rangle_A\left|t_2\right\rangle_D +\left|t_2\right\rangle_A\left|t_1\right\rangle_D\right)$ or $\left|\Phi_{A D}^{+}\right\rangle=\frac{1}{\sqrt{2}}\left(\left|t_1\right\rangle_A\left|t_1\right\rangle_D +\left|t_2\right\rangle_A\left|t_2\right\rangle_D\right)$, determined by the specific detector coincidence (${\widetilde{d}}_{\pm}d_\pm$ for $\ket{\Phi_{A D}^{+}}$ and ${\widetilde{d}}_{\pm}d_\mp$ for $\ket{\Psi_{A D}^{+}}$). The unwanted terms, such as $\ket{t_1t_2}_B\ket{00}_A$, are converted to $\ket{HV}$ and directed to the same output of PBS$_\pm$, resulting in no correct coincidence count.

Fig.~\ref{fig:MQRTPperformance} (a) illustrates the intrinsic success probability of entanglement swapping using linear optics and non-photon-number-resolving detectors, ignoring losses and multi-photon emission events, which can be derived from the probability of Bell-state heralded correctly at previous nesting level:
\begin{equation}
    p_{ES}(N)=\frac{1}{2}\bra{\phi_{N-1}}\rho_{N-1}\ket{\phi_{N-1}}^2,
\end{equation}
where $\rho_{N-1}$ represents the density matrix after entanglement swapping of nesting level $N-1$, and $\ket{\phi_{N-1}}$ represents the heralded Bell state. The derivation of $\rho_{N-1}$ is detailed in Appendix~\ref{appendix B}. The success probability $p_{ES}$ of all three protocols start from $\frac{1}{8}$, and quickly converges to $\frac{128}{625}$ with MQR-TM with PS and polarization-based TPI~\cite{PhysRevLett.98.240502,yuan_experimental_2008,PhysRevLett.119.170502,liu_heralded_2021}. In contrast, $p_{ES}$ continuously decreases for the MQR-TM protocol~\cite{ou2025multichannelhighdimensionalintegrated} and for widely-adopted ensemble-based SPI schemes~\cite{lago-rivera_telecom-heralded_2021} (including the DLCZ protocol~\cite{duan_long-distance_2001,yu_entanglement_2020,liu_creation_2024,doi:10.1126/science.1140300}). 

MQR-TM with PS successful combines the high generation rate of MQR-TM (SPI) schemes and the high fidelity robustness of polarization-based TPI schemes, achieving the currently the best overall performance in rate and fidelity in quantum repeater schemes based on PPS.

\begin{figure*}[t]
\centering
\includegraphics[width=0.95\linewidth]{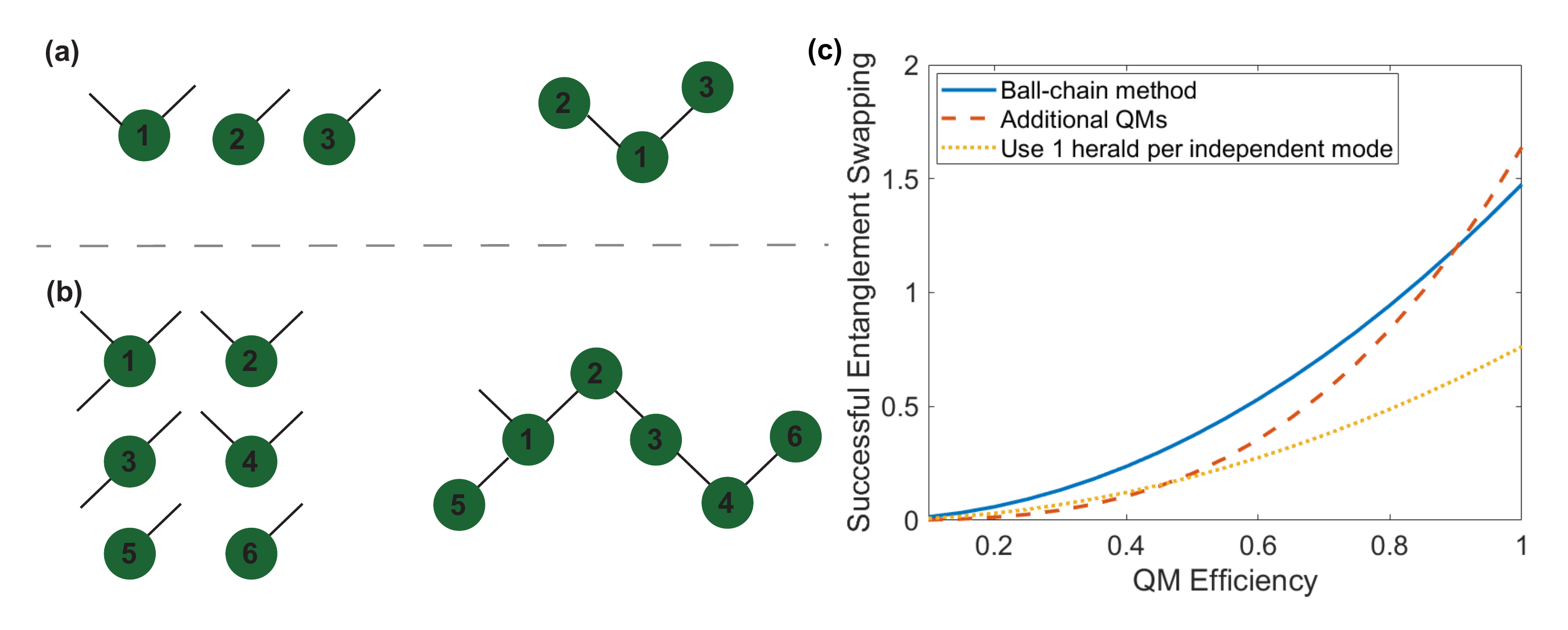}
\caption{Time-polarization conversion using the ball-chain method. \textbf{(a)} Case in which the independent modes with a single herald are sufficient to match all heralded temporal modes in the multi-herald independent modes. \textbf{(b)} Case in which the single-herald independent modes are insufficient, so the multi-herald independent modes are first linked into an acyclic chain and the remaining single-herald modes are attached to the free pins. \textbf{(c)} Successful entanglement swapping number per system cycle as a function of quantum memory efficiency using the ball-chain method (blue solid line), additional QMs (red dashed line), and only one herald per independent mode (yellow dotted line). Here we set $\eta_l=0.3$, $\rho=0.01$, $m=300$, $n=20$, and detector efficiency $\eta_D=0.9$. The comparison assumes sufficient heralds on the other side of the entanglement swapping.}
\label{fig:ballchainperformance}
\end{figure*}

Now we further consider multi-photon emissions, which primarily reduces fidelity in PPS-based quantum repeaters. Through a rigorous analysis of density matrices written in Fock-state Hilbert space, we derive the fidelities for different schemes (Fig.~\ref{fig:MQRTPperformance} (b)), as detailed in Appendix~\ref{appendix B}.
We set fixed efficiencies to study the fidelity deterioration with the nesting level. For clarity, we set the entanglement generation rate of the three schemes roughly equal, by taking $\rho=0.01$ for MQR-TM and ensemble-based SPI schemes and $\rho=0.1$ for polarization-based TPI schemes. As the nesting level increases, the distributed state gradually converges to the maximally mixed state within the post-selected subspace. The converged fidelity value is slightly lower than $\frac{1}{2}$ because our calculation distinguishes the photon number states, which is commonly neglected in practical quantum state tomography. At comparable EDR, the MQR-TM with PS achieves a fidelity as high as that of Ref.~\cite{PhysRevA.76.012301}, and outperforms other widely used schemes. Compared with the dual-rail DLCZ protocol using polarization-encoded entanglement swapping~\cite{PhysRevA.76.012301}, our protocol benefits from phase robustness, making it compatible with free-space quantum channels, as discussed in Section~\ref{sec:balloon}.


\section{Time-polarization conversion}
\label{sec:TPC}

The polarization-encoded BSM requires the two time-bin qubits to interfere with matched read-out times. However, the variable delays $t_1-t_2$ are generally different for neighboring elementary links. Consider QMs with $n$ independent modes, each containing $m$ sequential temporal modes. For independent multiplexing~\cite{pu_experimental_2017,zhang_fast_2024}, each mode can be read out individually, which makes the synchronization of time-bin qubits or their conversion to polarization qubits straightforward. In contrast, for dependent multiplexing~\cite{zhu_metropolitan-scale_2026,wvv1-6lg8,cui_metropolitan-scale_2025}, temporal modes can only be stored and retrieved sequentially, so an additional synchronization strategy is required.

In this section, we discuss the synchronization methods in system with both independent and dependent QM modes, for example an independently controllable multi-channel QM based on the atomic-frequency-comb protocol~\cite{z6lc-qw2d,ou2025multichannelhighdimensionalintegrated}. After heralding, each independent mode falls into one of three cases: no successful heralding, exactly one heralded temporal mode, or more than one heralded temporal mode. Modes with no heralding are ignored. If all successful independent modes contain only one heralded temporal mode, the repeater QM effectively functions as a RAQM, and any two independent modes can be read out with arbitrary relative delays. If an independent mode contains multiple heralded temporal modes, only one of them can be freely matched by using the independent read-out control, while the remaining heralded modes would be wasted without further optimization.

\begin{figure*}[t]
\centering 
\includegraphics[width=0.9 \linewidth]{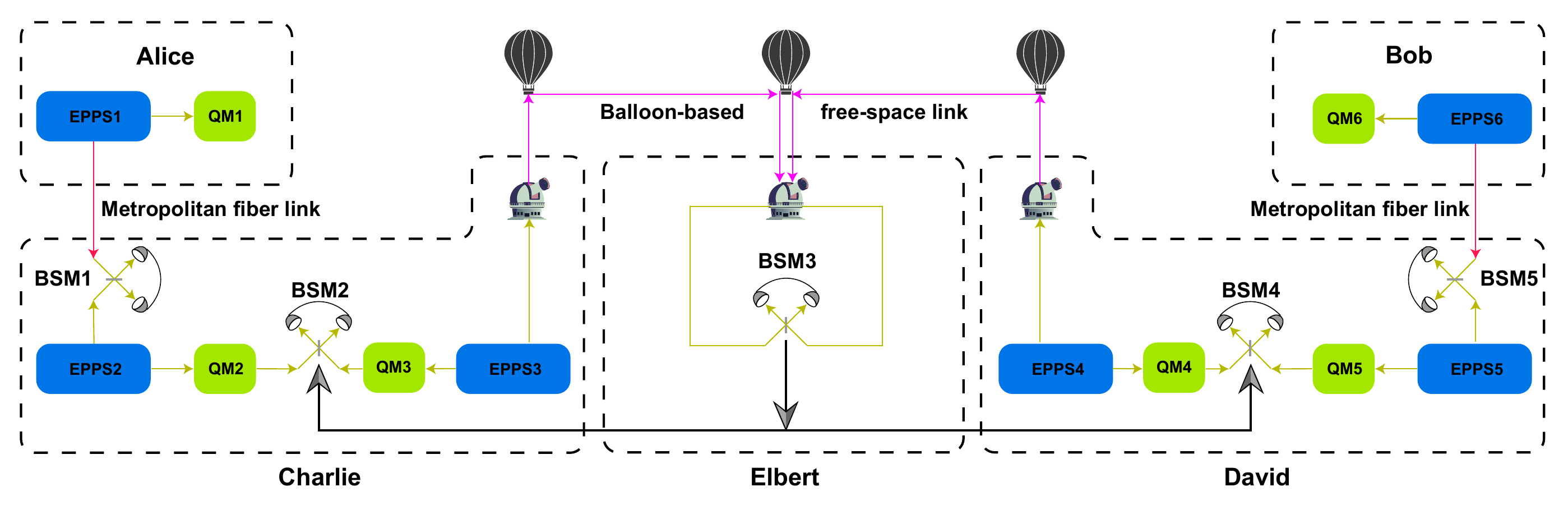}
    \caption{Schematic diagram of implementing semihierarchical MQR-TM with PS using balloon-based backbone channels. Distant entanglement distribution between servers (Charlie \& David) is performed through a decentralized global balloon-based free-space quantum channel~\cite{3cxd-t3g5}. All balloons are on an equal footing, which enable the network easily scalable. BSM between photons from Charlie and David is performed in a middle node Elbert. Meanwhile, multiple users establish entanglements to the corresponding local servers through conventional metropolitan fiber channel. EPPS2 and EPPS5 operate at a lower emission probability $\rho'=\rho\eta_{f}$ to balance the photon number from both sides, where $\eta_f$ is the fiber channel efficiency. After the entanglement generation with BSM1, BSM3, and BSM5, entanglement swapping is proceeded simultaneously with BSM2 and BSM4. With successful entanglement swapping at both servers, a global entanglement distribution between users is accomplished.}

\label{fig:TPF-QR}
\end{figure*}

To minimize the utilization of heralded modes without introducing additional QMs, we propose the ball-chain method. Each successful independent mode is represented as a ball, and each heralded temporal mode as a pin protruding from that ball. Pairing two heralded modes from different independent modes corresponds to connecting two pins. As shown in Fig.~\ref{fig:ballchainperformance}(a), if enough single-herald independent modes are available, all heralded modes from multi-herald independent modes can be matched. When such single-herald modes are insufficient, the multi-herald independent modes are first connected into an acyclic chain, and the remaining single-herald modes are then attached to the free pins of the chain, as shown in Fig.~\ref{fig:ballchainperformance}(b). Any residual single-herald modes are finally paired with each other. Obviously the ball-chain method is the optimal pairing without additional QM. The graph formed by any pairing method must be acyclic, because any cycle would imply a time conflict. An acyclic graph with $V$ vertices forms a forest with at most $V-1$ edges. In the analysis above, we neglect the possibility that heralded dependent modes in different independent modes may share identical time intervals, which would offer additional flexibility for the pairing process. Our calculation derives a lower bound of the optimal pairing number of time-bins. The exact expectation value of the number of pairings is derived in Appendix~\ref{SMsec1}.

The ball-chain method can synchronize more than one herald in every independent mode. However, it fixes the relative delays between the converted polarization qubits, which are generally different from the relative delays synchronized on the other side of the entanglement swapping. Therefore, the ball-chain method can only be used on one side of the entanglement swapping. In practical unbalanced elementary links, one can use one herald per independent mode on the high-entanglement-generation-rate side and the ball-chain method on the low-entanglement-generation-rate side, or use additional QMs to synchronize all heralds on the low-rate side and the ball-chain method on the high-rate side, depending on the QM efficiency. As shown in Fig.~\ref{fig:ballchainperformance}(c), the ball-chain method achieves the best performance under practical QM efficiencies, which makes it particularly useful for the hybrid-channel architecture discussed below.

\section{Implementing MQR-TM using balloon-based backbone channels}
\label{sec:balloon}

To make MQR-TM practically useful for global-scale quantum networking, the number of elementary links must be minimized. Inspired by our recent proposal for a hybrid quadruple-link quantum repeater (H4QR)~\cite{3cxd-t3g5}, we propose to implement MQR-TM with PS using a backbone channel based on a chain of stratospheric balloons, together with terrestrial fiber-based channels to flexibly connect multiple distributed users (Fig.~\ref{fig:TPF-QR}). We further adopt a semihierarchical configuration~\cite{PhysRevA.95.012319} with a nesting level of one, which significantly relaxes the demands on quantum storage lifetimes and mode capacity compared to H4QR~\cite{3cxd-t3g5}.

Elementary entanglements are generated using MQR-TM between users and servers (Alice \& Charlie and David \& Bob) through metropolitan fiber channel, with BSM1 and BSM5 located in the servers (Charlie and David); and simultaneously between Charlie \& David through balloon-based free-space channel, with BSM3 located in a middle server Elbert. After each system cycle of $\frac{L}{c}$, entanglement swapping is performed simultaneously at Charlie and David (BSM2 and BSM4) using MQR-TM with PS. The attempt of entanglement swapping operations is determined by the minimum number of entanglement generated in three elementary links. Since for long distance entanglement distribution, the entanglement generation through free-space channel is generally slower than local terrestrial entanglement generation, we use ball-chain method to convert the temporal qubits between Charlie and David, and use one herald each independent mode in QM 2 and QM 5. The distribution time of MQR-TM with PS is primarily determined by the expectation value of pairing numbers $\mathbb{E}[Z]$ between Charlie and David (Appendix~\ref{SMsec1}), which can be written as:
\begin{equation}
\label{eq:Ttot}
    T_{tot}= \frac{32L}{\text{min}\{\mathbb{E}[Z],\frac{n}{2}\}c\eta_M^4\eta_D^4},
\end{equation}
where the factor $32$ comes from the intrinsic errors of entanglement generation and BSM success probability using linear optics, $L$ is the total distribution distance, and $c$ is the light speed.

\begin{figure}
    \centering
    \includegraphics[width=1\linewidth]{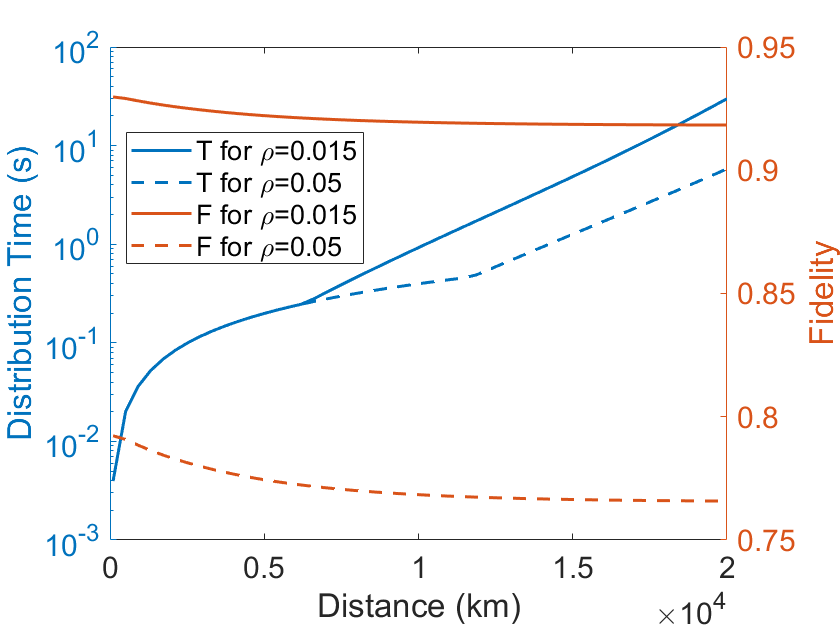}
    
    \caption{Distribution time and fidelity of semihierarchical MQR-TM with PS using different emission probabilities. The blue and red lines represent the distribution time and fidelity respectively, while the solid and dashed line represent $\rho=0.015$ and  $\rho=0.05$.
    The link efficiency follows the calculation in Ref.~\cite{3cxd-t3g5}, and other parameters are $\eta_M=0.8$, $\eta_D=0.9$, $m=300$, $n=20$ with the fiber channel length of 25 km. The blue lines coincide at short distance since the distribution time is limited by the QM mode capacities in the fiber channel.
    }
    \label{fig:H3QRperformance}
\end{figure}

By combining efficient temporal entanglement generation with low-loss free-space channels, we require only three elementary links to realize a global quantum network. Expensive telescopes are needed only at server nodes, which serve multiple users at the metropolitan scale through fiber links. Owing to the high heralding rate of MQR-TM, one can set a lower emission probability for the EPPS compared to that in H4QR, which in turn significantly improves the entanglement fidelity (from 70\% to 90\% at the same EDR, with $\rho$ reduced from 0.05 to 0.015, as shown in Fig.~\ref{fig:H3QRperformance}). The polarization‑based entanglement swapping ensures nearly deterministic distribution of temporal entanglement once a heralding event occurs. Furthermore, this semihierarchical structure drastically relaxes the requirement on quantum memory lifetime to a single system clock period $\frac{L}{c}$~\cite{PhysRevA.95.012319}, which is only 67 ms for 20000 km global entanglement distribution—more than an order of magnitude shorter than that in H4QR. The reduced lifetime requirement brings global-scale entanglement distribution within the lifetime range already demonstrated in several matter platforms, including crystals doped with Eu$^{3+}$~\cite{lv2025minutescalephotonicquantummemory}, Pr$^{3+}$~\cite{Hain_2025} and cold atomic ensembles~\cite{PhysRevLett.126.090501}.

The distribution times and fidelities of semihierarchical MQR-TM with PS are calculated (Fig.~\ref{fig:H3QRperformance}) using the free-space channel efficiency calculated in Ref.~\cite{3cxd-t3g5}. Sub-Hertz distribution rates are achieved at 10000 km distance, using SPDC based EPPS, Eu$^{3+}$:Y$_2$SiO$_5$-based QMs~\cite{meng_efficient_2026,liu_nonlocal_2024,zhu_metropolitan-scale_2026,lv2025minutescalephotonicquantummemory,ou2025multichannelhighdimensionalintegrated} and non-photon-number-resolving detectors, demonstrating the practical advantage of the proposed architecture. We choose $\rho=0.015$ and $\rho=0.05$ for calculation, which ensure a high fidelity exceeding 90\% and modest fidelity over $\frac{1}{\sqrt{2}}$ for CHSH-Bell inequality violation~\cite{zhu_metropolitan-scale_2026}, respectively, without the need of entanglement purification. Detailed feasibility and sensitivity analysis with different device parameters are provided in Appendix~\ref{SMsec0}. Benefiting from the semihierarchical structure~\cite{PhysRevA.95.012319}, the fidelity of MQR-TM with PS remains nearly distance‑independent, highlighting its potential for reliable entanglement distribution at the global scale.

\section{Conclusion}
\label{sec:conclusion}
To realize a global quantum network with PPS, we propose a systematic architecture combining three key ingredients: efficient and phase-robust entanglement generation based on time measurements, noise-filtering entanglement swapping via polarization encoding, and balloon-based backbone channels that minimize the nesting level. This design represents currently the most optimized PPS-based quantum repeater architecture, delivering superior overall performance in both rate and fidelity.

Numerical simulations, incorporating experimentally validated quantum memory parameters in Eu$^{3+}$:$\mathrm{Y_2SiO_5}$~\cite{3cxd-t3g5}, well-established SPDC-based PPS, and non-photon-number-resolving detectors, yield a sub-hertz entanglement-distribution rate over 10,000 km with a fidelity exceeding 90\%, thus offering a realistic path toward global-scale quantum networking in the near future.
 
\begin{acknowledgments}
P.-X. L. and Y.-P. L. contributed equally to this work. We thank Ke-Xuan Chen and Yi-Xuan Wang for helpful discussion. This work is supported by the Strategic Priority Research Program of the Chinese Academy of Sciences (No. XDB1740000), HFNL Self-Deployed Project (No. ZB2026020200), the Quantum Science and Technology-National Science and Technology Major Project (No. 2021ZD0301200), the National Natural Science Foundation of China (Nos. 12222411). Z.-Q.Z acknowledges the support from the Youth Innovation Promotion Association CAS.
\end{acknowledgments}

\section*{Data Availability}
The data that support the findings of this article are openly available~\cite{dataset}.

\appendix

\section{Details about the feasibility of MQR-TM with PS}
\label{SMsec0}

\begin{table*}
    \centering

    \begin{ruledtabular}
    \begin{tabular}{ccc}
        Parameter & 
        Value & 
        Description \\ 
        \hline
        
        $\lambda$ & 
        $1537$ nm & 
        Wavelength of flying photons \\
        
        $\eta_t, \eta_r$ & 
        $0.98$ & 
        Optical transmittance of transmitter, receiver \\
        
        $D_t$ (uplink/downlink channel) & 
        $0.2$ m & 
        Uplink/downlink transmitted beam diameter \\

        $D_t$ (horizontal channel) & 
        $0.6$ m & 
        Horizontal channel transmitted beam diameter \\

        $D_r$ (uplink/downlink/horizontal channel) & 
        $0.6$ m & 
        Uplink/downlink/horizontal channel receiver diameter \\
        
        $H$ & 
        $24$ km & 
        Height of balloons \\
        
        $h_0$ & 
        $2$ m & 
        Altitude of ground stations \\
        
        $\theta_z$ &
        $0$ &
        Zenith angle \\

        $N_\text{AO}$ & $10$ & Maximum radial order corrected by AO system \\

         $\bar{v}_\text{wind}$ &
        $10$ m/s &
        Average transverse wind velocity \\

        $\rho$ & 
        $0.015$ & 
        Emission probability of EPPS \\

        $\eta_M$ & 
        $0.8$ & 
        Efficiency of quantum memories \\

        $\eta_D$ & 
        $0.9$ & 
        Efficiency of single photon detectors \\

        $m$ & 
        $300$ & 
        Dependent modes capacity of a quantum memory \\

        $n$ & 
        $20$ & 
        Independent modes capacity of a quantum memory \\

        $\tau$ & 
        $0.2$ \textmu s & 
        Duration of one temporal mode \\

        $L_f$ & 
        $25$ km & 
        Fiber channel length from users to servers \\
        
    \end{tabular}
    \end{ruledtabular}

    \caption{\label{tab:simulation_parameters} Default parameters in calculation. We use parameters here in all calculations except for specifically stated.}
     
\end{table*}

In this section we describe the detailed consideration and assumption for practical implementation of our protocol. Besides, we provide the sensitivity analysis with device parameters. All parameters used in our calculation are shown in Table.~\ref{tab:simulation_parameters}, with the strict derivation of the EDR and fidelity provided in Appendix.~\ref{SMsec1} and \ref{appendix B}.

\subsection{Balloon-based quantum channel}
Here we briefly describe the analysis of the balloon-based quantum channel, which has been detailed in Ref.~\cite{3cxd-t3g5}.

As shown in Fig. \ref{fig:TPF-QR}, the whole channel includes two metropolitan fiber links connecting users to their local ground stations (Alice $\leftrightarrow$ Charlie, Bob $\leftrightarrow$ David), and two balloon-based free-space links between ground stations (Charlie $\leftrightarrow$ Elbert, David $\leftrightarrow$ Elbert), enabling global-scale entanglement distribution between multiple distributed users. 
 
A balloon-based free-space link is composed of a chain of balloons hovering at 24 km as aerial platforms. Each of them are equipped with acquisition, pointing, and tracking (APT) systems, telescopes with diameters of 0.6 m, and adaptive optical (AO) systems. Quantum signals are sent from a local ground station to the nearest balloon, reflected and re-focused by balloons in the midway, and finally, collected and coupled into single-mode fiber (SMF) by the distant ground station. 
 
We simulate the channel efficiency by incorporating all critical effects including beam diffraction, atmospheric attenuation, turbulence, scintillation, wavefront aberrations~\cite{andrews_laser_2005,scriminich_optimal_2022,PhysRevResearch.7.023199} as well as mechanical constraints such as pointing errors and position jitter of balloons. Furthermore, we optimize the beam waist positioning to minimize the influences of diffraction and beam wandering and employ AO correction to minimize the wavefront aberrations. A channel efficiency of -21 dB at 10,000 km can be reached for a global-scale entanglement distribution spanning 20,000 km, with approximately 92 relay balloons between Charlie (David) and Elbert. The full parameters is listed in Table~\ref{tab:simulation_parameters}.  

As for the feasibility of implementing balloon-based channel, Google Research has created a reinforcement learning–based flight controller, which has successfully maintained superpressure balloons in the stratosphere within 50 km of their station for 39 days \cite{bellemare_autonomous_2020}. More recent work has further reduced this deviation to under 10 km over 24 hours ~\cite{XU2022733}, which proves the huge potential of our protocol for practical application.
Also, some other high-altitude platforms such as vented solar balloons~\cite{10116024} and solar-powered drones~\cite{9450597}, can serve as effective carriers for free-space links as well.

\begin{figure*}[t]
\centering 
\includegraphics[width=0.9 \linewidth]{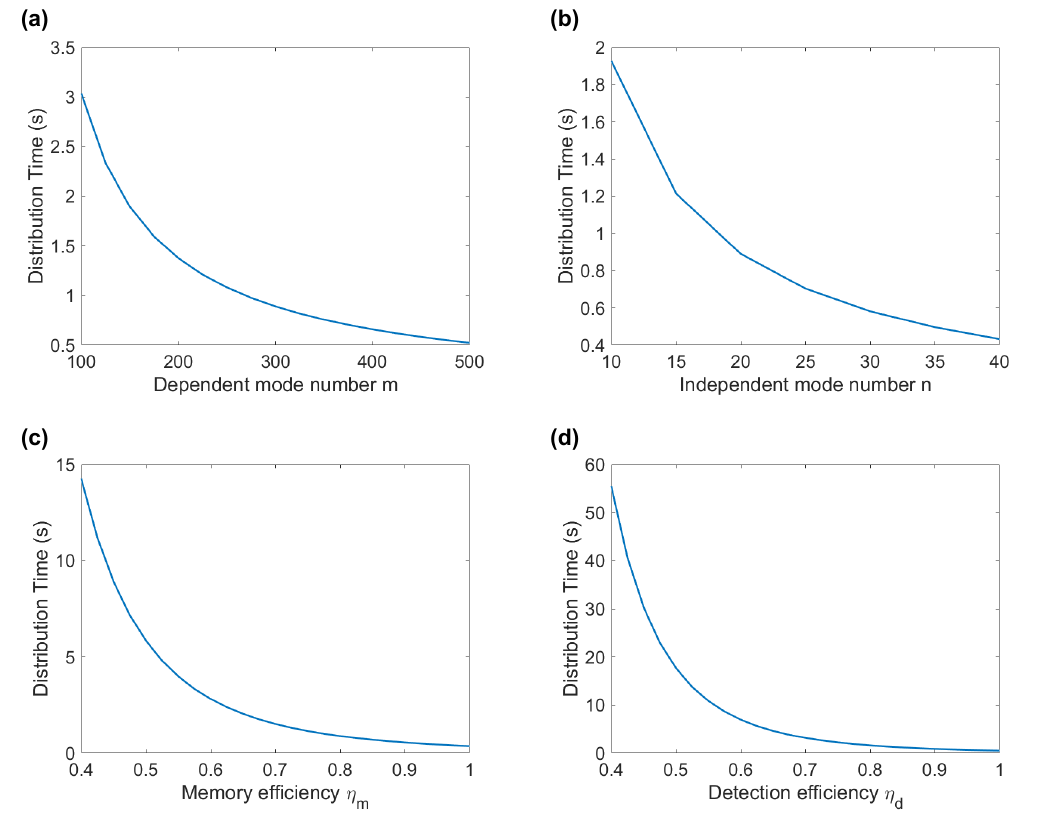}
    \caption{
Entanglement distribution time $T$ of MQRTM-PS over
$10\,000~\mathrm{km}$ as a function of \textbf{(a)} the number of dependent
modes per independent mode $m$, \textbf{(b)} the number of independent modes
$n$, \textbf{(c)} the memory efficiency $\eta_m$, and \textbf{(d)} the detection
efficiency $\eta_d$. Each parameter is varied individually, with
the remaining parameters fixed as listed in Table.~\ref{tab:simulation_parameters}.
} 
\label{fig:10000kmsensitivity}
\end{figure*} 

\subsection{Considerations and assumptions for photon sources, quantum memories, detectors, and TPC}
\label{sec:device_assumptions}

In addition to the balloon-based free-space channel, the performance of the proposed protocol depends on the photon sources, QMs, single-photon detectors, and TPC. Here we summarize the corresponding assumptions and estimate the influence of their nonidealities. 

For MQR-TM with temporal mode duration of $\tau$ and modes number of $mn$, the coherence time of EPPS needs to be significantly longer than $mn\tau$. A practical choice is using continuous-wave SPDC based EPPS, with the duration of one temporal mode $\tau$ set artificially by the bandwidth of QMs ($\tau\geq\Gamma_{\rm QM}^{-1}$).
Here we set $\tau=0.2~\mu\mathrm{s}$ to match the bandwidth of long-lived $\mathrm{Eu}^{3+}$:$\mathrm{Y}_2\mathrm{SiO}_5$ or $\mathrm{Pr}^{3+}$:$\mathrm{Y}_2\mathrm{SiO}_5$ based QMs. We use emission probability $\rho$ to represent the average number of emitted photons in each temporal mode, which determines the entanglement fidelity primarily, and will be fully analyzed in Appendix~\ref{appendix B}. 
 
The efficiency of ensemble-based QMs decays with time as $\eta_M=\eta_M(t)$, as a result of decoherence. However, for semihierarchical quantum repeaters, we only care about the efficiency after one system clock $\eta_M(t=L/c)$. After a system clock, successfully distributed entanglements will be retrieved, and all QMs will be reset. Therefore, we could use one parameter $\eta_M$ to depict the performance of QMs. Since the lifetime of $\mathrm{Eu}^{3+}$:$\mathrm{Y}_2\mathrm{SiO}_5$ based QMs (27.6 s~\cite{lv2025minutescalephotonicquantummemory}) could be much greater than the required system clock over 20000 km (66.7 ms), we here use the zero-delay storage efficiency of $\eta_M=0.8$ in Ref.~\cite{meng_efficient_2026} for calculation.
Provided that the dephasing is common to all time bins and that the memory introduces negligible additional photons, this loss does not reveal which-time-bin information. Consequently, it reduces the entanglement distribution rate while leaving the state conditioned on successful retrieval unchanged. The typical conditional qubit-storage fidelity of rare-earth-ion based QMs is over 99\%, supporting the use of a nearly pure-loss memory channel in the present calculation.

For detection, we assume fiber-coupled superconducting nanowire single-photon detectors (SNSPDs) with a system detection efficiency $\eta_D=0.90$. System efficiencies as high as $98.0(5)\%$ have been reported at $1550~\mathrm{nm}$~\cite{Reddy:20}. A typical dark count rate of SNSPDs is lower than 1 Hz. The probability of a dark count in one temporal-mode window is $p_{\rm dc}=R_{\rm dc}\tau=10^{-7}$, which is negligible compared to the EDR of about $10^{-4}$ per mode. 

Time-polarization conversion (TPC) in QMR-TM has been demonstrated in our recent work~\cite{zhu_metropolitan-scale_2026} based on unbalanced 
Mach–Zehnder interferometers and introduces dephasing noise. However in our protocol, TPC can be realized deterministically by mapping different spacial QM modes to optical path with half-wave plate on different angle, which could implemented by acousto-optical deflectors and introduces no additional noise. The time sequence of TPC have been detailed in Section.~\ref{sec:TPC}. Considering the loss of TPC, the EDR of MQR-TM with PS should be multiplied by $\eta_{TPC}^4$.

The quality of two-photon interference is determined jointly by the
spectral-temporal indistinguishability of the photons and the coincidence
window used for postselection. Let $T_w$ denote the coincidence window
and let $\eta_{T_w}$ denote the probability that a correlated photon pair
is accepted within this window. A narrower $T_w$ selects events with
smaller relative arrival-time differences and suppresses accidental
coincidences and multipair backgrounds, thereby increasing the observed
Hong--Ou--Mandel visibility $V_{\rm HOM}(T_w)$. Increasing $T_w$, in
contrast, accepts a larger fraction of the photon wave packet and improves
the entanglement-distribution rate, while also including more temporally
mismatched and accidental events. This produces an intrinsic trade-off
between rate and fidelity in practical implementation. In our metropolitan-scale experiment, photons
with a linewidth of approximately $10~\mathrm{MHz}$ exhibited
$V_{\rm HOM}=95.9(2)\%$ for $T_w=20~\mathrm{ns}$, whereas the acceptance
probability $\eta_{T_w}$ increased from approximately $44\%$ to $90\%$
when $T_w$ was enlarged from $15$ to $40~\mathrm{ns}$%
~\cite{zhu_metropolitan-scale_2026}. For that fixed-delay implementation,
the distribution rate scales as
$R_{\rm EDR}\propto T_w\eta_{T_w}^{\,2}$. However for our MQR-TM with PS protocol, two photons arrived with any delay could constitute a time-bin qubit. The only efficiency loss appears in entanglement swapping process, which leads to a EDR reduction of $R_{\rm EDR}\propto\eta_{T_w}^{\,4}$. Since $\eta_{T_w}$ and $\eta_{TPC}$ act the same with $\eta_M$ in the calculation of EDR as quartic relationship, we can use effective QM efficiency $\eta_{M_{eff}}=\eta_M\eta_{T_w}\eta_{TPC}$ to replace $\eta_M$ in Eq.~\ref{eq:Ttot} for a more realistic estimate.

\subsection{Dependence on system parameters}

Here we examine the dependence of our protocol to memory and detector parameters. As shown in Fig.~\ref{fig:H3QRperformance}, the fidelity is nearly independent with the distance (or device efficiencies), therefore we could only consider the distribution time.

The distribution time $T_{tot}$ is dependent on the number of dependent modes per independent mode $m$, the number of independent modes $n$, the memory efficiency $\eta_m$, and the detection efficiency $\eta_d$, as derived in Eq.~\ref{eq:Ttot}, Eq.~\ref{eq:EZ}. Numerical computations are calculated at a total distance of $10\,000~\mathrm{km}$, as shown in Fig.~\ref{fig:10000kmsensitivity}. 
The mode numbers affect the pairing number $\mathbb{E}[Z]$, which demonstrates an approximately inverse
dependence over a long range (Fig.~\ref{fig:10000kmsensitivity} (a-b)). However the independent modes number $n$ determines the upper bound of $\mathbb{E}[Z]$ by $n-1$, so increasing $m$ eventually gives diminishing returns.

The distribution time is more sensitive to $\eta_D$ than $\eta_M$ (Fig.~\ref{fig:10000kmsensitivity} (c-d)). The memory efficiency $\eta_M$ only appears in the denominator of Eq.~\ref{eq:Ttot}, demonstrating a strict inverse quartic relationship. A reduction in detection efficiency
additionally lowers the elementary-link generation probability
and hence the pair yield, further increasing the required time.

\section{Expectation value of paired time-bin qubits}
\label{SMsec1}

Here we derive the expectation of pairing number using ball-chain method.
The probability that a given temporal mode successfully heralds is \(p=1-(1-\rho\eta_D\eta_l)^2\). For each independent mode \(j = 1,\dots,n\), define
\begin{equation}
X_j \sim \mathrm{Binomial}(m, p)
\end{equation}
as the number of heralded temporal modes in that independent mode. The random variables \(X_1,\dots,X_n\) are independent and identically distributed. Their probability mass function is
\begin{equation}
P(X_j = x) = \binom{m}{x} p^x (1-p)^{m-x}, \quad x = 0,1,\dots,m.
\end{equation}
Denote \(q_x = P(X_j = x)\), and in particular \(q_0 = (1-p)^m\).

The total number of independent modes that contain at least one heralded event is
\begin{equation}
V = \sum_{j=1}^{n} \mathbf{1}_{\{X_j > 0\}},
\end{equation}
and the total number of heralded temporal modes is
\begin{equation}
K = \sum_{j=1}^{n} X_j.
\end{equation}

The total number of time-bins generated by ball-chain method, denoted by $Z$, can be derived as:
\begin{equation}
    Z=\min[\max(V-1, 0), \lfloor K/2\rfloor],
\end{equation}

To find \(\mathbb{E}[Z]\), we need the joint probability \(P(V=v, K=k)\) for all feasible \(v\) and \(k\). First, choose which \(v\) out of \(n\) independent modes are successful (i.e., have \(X_j>0\)); there are \(\binom{n}{v}\) ways. The remaining \(n-v\) modes must have \(X_j=0\), each with probability \(q_0\), contributing a factor \(q_0^{\,n-v}\).

Now consider the \(v\) successful modes. Their individual counts \(X_j\) are at least \(1\) and sum to \(k\). To capture the distribution of this sum, we introduce the generating function for a single successful mode (excluding the case \(x=0\)):
\begin{equation}
R(t) = \sum_{x=1}^{m} q_x \, t^x = \sum_{x=1}^{m} \binom{m}{x} p^x (1-p)^{m-x} t^x.
\end{equation}
The generating function for the sum of \(v\) independent such variables is \((R(t))^v\). Therefore, the probability that the sum equals \(k\) is the coefficient of \(t^k\) in \((R(t))^v\), denoted by \([t^k](R(t))^v\).

Combining all factors, we obtain
\begin{equation}
P(V=v, K=k) = \binom{n}{v} q_0^{\,n-v} \, [t^k] \bigl(R(t)\bigr)^v,
\end{equation}
for \(v = 1,\dots,n\) and \(k = v, v+1, \dots, v m\). For \(v=0\), necessarily \(K=0\) and the probability is \(q_0^{\,n}\).

Since \(Z = 0\) when \(v=0\), we can restrict the summation to \(v \ge 1\). Using the joint distribution, the expectation is
\begin{equation}
\mathbb{E}[Z] = \sum_{v=1}^{n} \sum_{k=v}^{v m} \min\{v-1,\; \lfloor k/2 \rfloor\} \; P(V=v, K=k).
\end{equation}
Substituting the expression for \(P(V=v,K=k)\) yields
\begin{equation}
\label{eq:EZ}
\mathbb{E}[Z] = \sum_{v=1}^{n} \sum_{k=v}^{v m} \min\{v-1,\; \lfloor k/2 \rfloor\} \;
\binom{n}{v} q_0^{\,n-v} \; [t^k] \bigl(R(t)\bigr)^v.
\end{equation}
This is the exact formula for the expected number of time-bin qubits produced by the ball-chain method.
For using one herald per independent mode, the expectation of pairing number is 
\begin{equation}
\mathbb{E}[Z'] = \frac{n(1-q_0)}{2},
\end{equation}
and for using additional QM, the expectation of pairing number is 
\begin{equation}
\mathbb{E}[Z''] = \eta_M\frac{nmp}{2}.
\end{equation}

Obviously the ball-chain method is the optimal pairing without additional QM. The graph formed by any pairing method must be acyclic, because any cycle would imply a time conflict. An acyclic graph with $V$ vertices forms a forest with at most $V-1$ edges. In the analysis above, we neglect the possibility that heralded dependent modes in different independent modes may share identical time intervals, which would offer additional flexibility for the pairing process. Our calculation derives a lower bound of the optimal pairing number of time-bins.


\section{Fidelity of Different Protocols}
\label{appendix B}
The main idea of MQR-TM with PS is shown in Fig.~\ref{fig:MQRTP}. In the entanglement generation process, for example, Alice and Bob, the state of photons emitted by SPDC at $t_1$ can be written as

\begin{equation}
    (1 + \sqrt{\rho}{A^{\dagger}}{a^{\dagger}} + \frac{\rho}{2} ({A^{\dagger}})^2({a^{\dagger}})^2 + O(\rho^{3/2}))\ket{0},
\label{eq:SPDC}
\end{equation}
where $A$ and $a$ denote photons stored locally and transmitted for BSM, respectively. At Alice, it can be written as

\begin{equation}
    \ket{\psi}_{A_1a_1} = \ket{00}_{A_1a_1} + \sqrt{\rho}\ket{11}_{A_1a_1} + {\rho}\ket{22}_{A_1a_1}.
\end{equation}
Similarly, the state of the emitted photons at Bob is

\begin{equation}
    \ket{\psi}_{B_1b_1} = \ket{00}_{B_1b_1} + \sqrt{\rho}\ket{11}_{B_1b_1} + {\rho}\ket{22}_{B_1b_1}.
\end{equation}
The whole initial state is the direct product of the two

\begin{equation}
    \ket{\psi}_{A_1a_1B_1b_1} = \ket{\psi}_{A_1a_1} \otimes \ket{\psi}_{B_1b_1}.
\end{equation}
Adjust the subscript order, then we get $\ket{\psi}_{A_1a_1b_1B_1}$. Transform the photon number of $a$, $b$ to detector counts through operator transformation relations

\begin{equation}
    d=\frac{a+b}{\sqrt{2}}, \ \widetilde{d}=\frac{a-b}{\sqrt{2}}.
\end{equation}
Then the state can be written as $\ket{\psi}_{A_1d_1\widetilde{d}_1B_1}$, and

\begin{equation}
    \rho_{A_1d_1\widetilde{d}_1B_1}=\ket{\psi}_{A_1d_1\widetilde{d}_1B_1}\bra{\psi}_{A_1d_1\widetilde{d}_1B_1}
\end{equation}
Consider non-photon-number-resolving detectors, only one click in mode $d$ corresponds to the POVM matrix as

\begin{equation}
    \Pi_{d}= \sum_{n_d,n_{\widetilde{d}}}(1-(1-\eta_l\eta_D)^{n_d})(1-\eta_l\eta_D)^{n_{\widetilde{d}}}\ket{n_d,n_{\widetilde{d}}}\bra{n_d,n_{\widetilde{d}}},
\end{equation}
where $n_d$ and $n_{\widetilde{d}}$ denote the detector counts mentioned above, $\eta_l$ is the elementary link efficiency and $\eta_D$ is the detector efficiency. The state after detection is

\begin{equation}
    \rho_{A_1B_1}=\frac{Tr_{d_1\widetilde{d}_1}[(\mathbb{I}_{A_1}\otimes\Pi_d\otimes\mathbb{I}_{B_1})\cdot\rho_{A_1d_1\widetilde{d}_1B_1}]}{Tr[(\mathbb{I}_{A_1}\otimes\Pi_d\otimes\mathbb{I}_{B_1})\cdot\rho_{A_1d_1\widetilde{d}_1B_1}]}.
\end{equation}
One click in mode $d$ at $t_2$ also lead to a similar collapsed state $\rho_{A_2B_2}$. As discussed above, in ideal case, two clicks at the same detector corresponds to the Bell state 

\begin{equation}
\begin{aligned}
    \ket{\Psi^+_{AB}}&=\frac{1}{\sqrt{2}}(\ket{t_1}_A\ket{t_2}_B+\ket{t_2}_A\ket{t_1}_B) \\
    &=\frac{1}{\sqrt{2}}(\ket{1001}+\ket{0110})_{A_1B_1A_2B_2},
\end{aligned}  
\end{equation}
while the actual state is

\begin{equation}
    \rho_{A_1B_1A_2B_2}=\rho_{A_1B_1}\otimes\rho_{A_2B_2}.
\label{eq:rho_ABAB}
\end{equation}
Adjust the subscript order, then we get $\rho_{A_1A_2B_1B_2}$. The same process happens between Charlie and David and we denote the state as $\rho_{C_1C_2D_1D_2}$.

Before conducting the polarization BSM, we transfer the time-bin states of Bob and Charlie to polarization states according to $t_1\rightarrow H$, $t_2\rightarrow V$, then we get

\begin{equation}
    \begin{aligned}
    &\rho_{A_1A_2B_1B_2}\rightarrow\rho_{A_1A_2B_HB_V},\\
    &\rho_{C_1C_2D_1D_2}\rightarrow\rho_{C_HC_VD_1D_2},
    \end{aligned}
\end{equation}

\begin{equation}
    \rho_{ABCD}=\rho_{A_1A_2B_HB_V}\otimes\rho_{C_HC_VD_1D_2}
\end{equation}
Transform the photon number of $B_H, B_V, C_H,C_V$ to detector counts according to relations

\begin{equation}
\begin{aligned}
    &d_\pm=\frac{B_H+B_V\pm C_H\mp C_V}{2},\\
    &\widetilde{d}_\pm=\frac{\pm B_H\mp B_V+ C_H+C_V}{2},
\end{aligned}
\label{eq:BSM-I}
\end{equation}
and the state becomes $\rho_{A_1A_2d_+d_-\widetilde{d}_+\widetilde{d}_-D_1D_2}$. Here, we suppose each detector counts up to two by ignoring higher-order terms due to the negligible excitation probability. Twofold coincident detection $d_+-\widetilde{d}_-$ ideally corresponds to the state
\begin{equation}
    \begin{aligned}
    \ket{\Psi^+_{AD}}&=\frac{1}{\sqrt{2}}(\ket{t_1}_A\ket{t_2}_D+\ket{t_2}_A\ket{t_1}_D) \\
    &=\frac{1}{\sqrt{2}}(\ket{1001}+\ket{0110})_{A_1A_2D_1D_2}.
    \end{aligned}
\end{equation}
The POVM matrix of the detection can be written as

\begin{widetext}
\begin{equation}
    \Pi_{d_+\widetilde{d}_-}=\sum_{n_{d_\pm}, n_{\widetilde{d}_\pm}}(1-(1-\eta_M\eta_D)^{n_{d_+}})(1-\eta_M\eta_D)^{n_{d_-}}
    (1-\eta_M\eta_D)^{n_{\widetilde{d}_+}}(1-(1-\eta_M\eta_D)^{n_{\widetilde{d}_-}})
    \ket{n_{d_+},n_{d_-},n_{\widetilde{d}_+},n_{\widetilde{d}_-}}\bra{n_{d_+},n_{d_-},n_{\widetilde{d}_+},n_{\widetilde{d}_-}},
\end{equation}
\end{widetext}
where $\eta_M$ is the memory efficiency, and the collapsed state is

\begin{widetext}
\begin{equation}
    \rho_{A_1A_2D_1D_2}=\frac{Tr_{d_\pm\widetilde{d}_\pm}[(\mathbb{I}_{A_1A_2}\otimes\Pi_{d_+\widetilde{d}_-}\otimes\mathbb{I}_{D_1D_2})\cdot\rho_{A_1A_2d_+d_-\widetilde{d}_+\widetilde{d}_-D_1D_2}]}{Tr[(\mathbb{I}_{A_1A_2}\otimes\Pi_{d_+\widetilde{d}_-}\otimes\mathbb{I}_{D_1D_2})\cdot\rho_{A_1A_2d_+d_-\widetilde{d}_+\widetilde{d}_-D_1D_2}]}.
\end{equation}
\end{widetext}
After successive entanglement swapping operations as discussed above, the state $\rho_{A_1A_2Z_1Z_2}$ is distributed between the distant locations A and Z. Finally, we post-select the state $A_1Z_2$ or $A_2Z_1$, which corresponds to the twofold coincidence counting events written as

\begin{widetext}
\begin{equation}  
    \Pi_{A_1Z_2}=\sum_{\small
    \begin{aligned}
    &n_{A_1},n_{A_2}\\
    &n_{Z_1},n_{Z_2}
    \end{aligned}
    }(1-(1-\eta_M\eta_D)^{n_{A_1}})(1-\eta_M\eta_D)^{n_{A_2}+n_{Z_1}}(1-(1-\eta_M\eta_D)^{n_{Z_2}})
    \ket{n_{A_1},n_{A_2},n_{Z_1},n_{Z_2}}\bra{n_{A_1},n_{A_2},n_{Z_1},n_{Z_2}},
\end{equation}
\end{widetext}

\begin{widetext}
\begin{equation}  
    \Pi_{A_2Z_1}=\sum_{\small
    \begin{aligned}
    &n_{A_1},n_{A_2}\\
    &n_{Z_1},n_{Z_2}
    \end{aligned}
    }(1-\eta_M\eta_D)^{n_{A_1}+n_{Z_2}}(1-(1-\eta_M\eta_D)^{n_{A_2}})(1-(1-\eta_M\eta_D)^{n_{Z_1}})
    \ket{n_{A_1},n_{A_2},n_{Z_1},n_{Z_2}}\bra{n_{A_1},n_{A_2},n_{Z_1},n_{Z_2}}.
\end{equation}
\end{widetext}
The post-selected state is

\begin{equation}
    \rho_{post}=\frac{(\Pi_{A_1Z_2}+\Pi_{A_2Z_1})\cdot\rho_{A_1A_2Z_1Z_2}}{Tr((\Pi_{A_1Z_2}+\Pi_{A_2Z_1})\cdot\rho_{A_1A_2Z_1Z_2})},
\end{equation}
and the conditionally fidelity is

\begin{equation}
    F=\bra{\Psi^+_{AZ}}\rho_{post}\ket{\Psi^+_{AZ}},
\end{equation}
where

\begin{equation}
    \begin{aligned}
    \ket{\Psi^+_{AZ}}&=\frac{1}{\sqrt{2}}(\ket{t_1}_A\ket{t_2}_Z+\ket{t_2}_A\ket{t_1}_Z) \\
    &=\frac{1}{\sqrt{2}}(\ket{1001}+\ket{0110})_{A_1A_2Z_1Z_2}.
    \end{aligned}
\end{equation}

For protocols with separated SPI based entanglement swapping, for example conventional MQR-TM and single-rail DLCZ, the analysis is the same as Eq.~\ref{eq:SPDC}-~\ref{eq:rho_ABAB}. Without transference to polarization state, the product state before BSM can be written as $\rho_{ABCD}=(\rho_{A_1B_1}\otimes\rho_{C_1D_1})\otimes(\rho_{A_2B_2}\otimes\rho_{C_2D_2})$. Then, photons stored in $B_1, C_1$ ($B_2, C_2$) are read out spontaneously to the BS. Analogous to the process of entanglement generation, only one click in mode $d$ at both $t_1$ and $t_2$ collapse the state by POVM measurement

\begin{widetext}
\begin{equation}
\begin{aligned}    \rho_{AD}&=\frac{Tr_{d_1\widetilde{d}_1d_2\widetilde{d}_2}[(\mathbb{I}_{A_1}\otimes\Pi_d\otimes\mathbb{I}_{D_1})\otimes(\mathbb{I}_{A_2}\otimes\Pi_d\otimes\mathbb{I}_{D_2})\cdot(\rho_{A_1d_1\widetilde{d}_1D_1}\otimes\rho_{A_2d_2\widetilde{d}_2D_2})]}{Tr[(\mathbb{I}_{A_1}\otimes\Pi_d\otimes\mathbb{I}_{D_1})\otimes(\mathbb{I}_{A_2}\otimes\Pi_d\otimes\mathbb{I}_{D_2})\cdot(\rho_{A_1d_1\widetilde{d}_1D_1}\otimes\rho_{A_2d_2\widetilde{d}_2D_2})]}\\
&=\frac{Tr_{d_1\widetilde{d}_1}[(\mathbb{I}_{A_1}\otimes\Pi_d\otimes\mathbb{I}_{D_1})\cdot\rho_{A_1d_1\widetilde{d}_1D_1}]}{Tr[(\mathbb{I}_{A_1}\otimes\Pi_d\otimes\mathbb{I}_{D_1})\cdot\rho_{A_1d_1\widetilde{d}_1D_1}]}\otimes\frac{Tr_{d_2\widetilde{d}_2}[(\mathbb{I}_{A_2}\otimes\Pi_d\otimes\mathbb{I}_{D_2})\cdot\rho_{A_2d_2\widetilde{d}_2D_2}]}{Tr[(\mathbb{I}_{A_2}\otimes\Pi_d\otimes\mathbb{I}_{D_2})\cdot\rho_{A_2d_2\widetilde{d}_2D_2}]}\\
&=\rho_{A_1D_1}\otimes\rho_{A_2D_2}.
\end{aligned}
\end{equation}
\end{widetext}
This implies that we can always separately handle the BS detection between the earlier and later time-bin bits, and take the direct product to obtain the overall transmission state. Finally, we post-select the state $A_1Z_2$ or $A_2Z_1$ after $\rho_{AZ}=\rho_{A_1Z_1}\otimes\rho_{A_2Z_2}$.

\begin{figure}[t]
\centering 
\includegraphics[width=0.5 \linewidth]{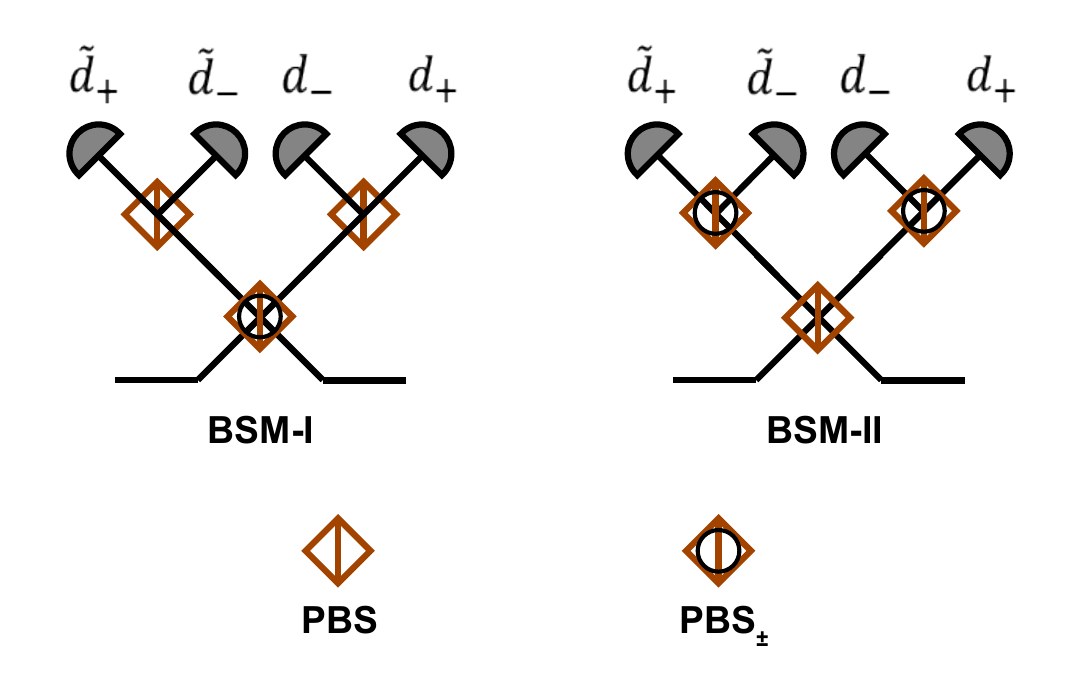}
    \caption{Illustration of BSM-\uppercase\expandafter{\romannumeral1} and BSM-\uppercase\expandafter{\romannumeral2}
}     
\label{fig:BSMtype}
\end{figure}

For protocols with polarization-based TPI, as detailed discussed in Ref.~\cite{PhysRevLett.119.170502}, we conduct the BSM-\uppercase\expandafter{\romannumeral1} for entanglement generation and BSM-\uppercase\expandafter{\romannumeral2} for entanglement swapping, selecting $\Phi^+$ by twofold coincident detection on $d_+$ and $\widetilde{d_+}$. The diagrams of the two types of BSM are shown in Fig.~\ref{fig:BSMtype}. The polarization-encoded state of photons emitted by SPDC can be written as

\begin{widetext}
\begin{equation}
\begin{aligned}
    &(1 + \sqrt{\rho}(\frac{{A_H^{\dagger}}{a_H^{\dagger}+A_V^{\dagger}}{a_V^{\dagger}}}{\sqrt{2}}) + \frac{\rho}{2} (\frac{{A_H^{\dagger}}{a_H^{\dagger}+A_V^{\dagger}}{a_V^{\dagger}}}{\sqrt{2}})^2 + O(\rho^{3/2}))\ket{0}\\
    \simeq&(\ket{0000}+\sqrt{\rho}\frac{\ket{1010}+\ket{0101}}{\sqrt{2}}+\rho\frac{\ket{2020}+\ket{1111}+\ket{0202}}{2})_{A_HA_Va_Ha_V}
\end{aligned}
\end{equation}
\end{widetext}
where $A$ and $a$ denote photons stored locally and transmitted for BSM, respectively. The photon state at Alice and Bob can be thus
denoted as $\rho_{A_HA_Va_Ha_V}$ and $\rho_{B_HB_Vb_Hb_V}$, respectively. Transform the photon number of $a_H, a_V, b_H,b_V$ to detector counts according to relations similar to Eq.~\ref{eq:BSM-I} and conduct the POVM measurement with the matrix $\Pi_{d_+\widetilde{d_+}}$, the distributed state is $\rho_{A_HA_VB_HB_V}$. The swapping follows the same process except the different transformation rules of BSM-\uppercase\expandafter{\romannumeral2}

\begin{equation}
\begin{aligned}
    &d_\pm=\frac{B_H\pm C_V}{\sqrt{2}},\\
    &\widetilde{d}_\pm=\frac{C_H\pm B_V}{\sqrt{2}}.
\end{aligned}
\end{equation} 
With the final distributed state $\rho_{A_HA_VZ_HZ_V}$, we post-select the state $A_HZ_H$ and $A_VZ_V$ with $\Pi_{A_HZ_H}$ and $\Pi_{A_VZ_V}$ and calculate the fidelity

\begin{equation}
    F_{pol}=\bra{\Phi^+_{AZ}}\rho_{post}\ket{\Phi^+_{AZ}},
\end{equation}
where

\begin{equation}
    \begin{aligned}
    \ket{\Phi^+_{AZ}}&=\frac{1}{\sqrt{2}}(\ket{H}_A\ket{H}_Z+\ket{V}_A\ket{V}_Z) \\
    &=\frac{1}{\sqrt{2}}(\ket{1010}+\ket{0101})_{A_HA_VZ_HZ_V}.
    \end{aligned}
\end{equation}

\bibliography{mainropp}
\end{document}